\documentclass[aps,prapplied,reprint,superscriptaddress,amsmath,amssymb,floatfix]{revtex4-2}
\usepackage[T1]{fontenc}
\usepackage[utf8]{inputenc}
\usepackage{graphicx}
\usepackage{lmodern}
\usepackage{booktabs}
\usepackage{placeins}
\usepackage{xcolor}
\usepackage[hidelinks]{hyperref}
\newcommand{\YBCO}{YBa$_2$Cu$_3$O$_{7-\delta}$}
\newcommand{\MoRe}{Mo$_{0.6}$Re$_{0.4}$}
\begin{document}
\raggedbottom

\title{Compact high-Q Terahertz Resonators: HTSC versus BCS Reflectors}
\author{A. Terentiev}
\affiliation{Moscow Institute of Physics and Technology, 141700 Dolgoprudny, Russia}
\author{E. S. Zhukova}
\affiliation{Moscow Institute of Physics and Technology, 141700 Dolgoprudny, Russia}
\author{A. E. Parafin}
\affiliation{Institute for Physics of Microstructures of the Russian Academy of Sciences, Nizhny Novgorod, Russia}
\author{D. V. Masterov}
\affiliation{Institute for Physics of Microstructures of the Russian Academy of Sciences, Nizhny Novgorod, Russia}
\author{S. A. Pavlov}
\affiliation{Institute for Physics of Microstructures of the Russian Academy of Sciences, Nizhny Novgorod, Russia}
\author{A. Melentev}
\affiliation{HSE University, 101000 Moscow, Russia}
\affiliation{Moscow Institute of Physics and Technology, 141700 Dolgoprudny, Russia}
\author{V. S. Stolyarov}
\affiliation{HSE University, 101000 Moscow, Russia}
\affiliation{Moscow Institute of Physics and Technology, 141700 Dolgoprudny, Russia}
\author{V. Neverov}
\affiliation{HSE University, 101000 Moscow, Russia}
\affiliation{Moscow Institute of Physics and Technology, 141700 Dolgoprudny, Russia}
\author{A. Krasavin}
\affiliation{HSE University, 101000 Moscow, Russia}
\affiliation{National Research Nuclear University MEPhI, 115409 Moscow, Russia}
\author{N. Kononova}
\affiliation{HSE University, 101000 Moscow, Russia}
\author{A. Vagov}
\affiliation{HSE University, 101000 Moscow, Russia}
\author{B. P. Gorshunov}
\affiliation{HSE University, 101000 Moscow, Russia}
\affiliation{Moscow Institute of Physics and Technology, 141700 Dolgoprudny, Russia}
\begin{abstract}
We report a comprehensive terahertz study of a monolithic Fabry--Pérot resonator employing \YBCO{} high-temperature superconducting films as reflectors. Building on earlier single-plate YBCO etalons, we resolve narrow resonances in the lower THz band and compare their frequency- and temperature-dependent performance with published data on the resonator based on the Bardeen--Cooper--Schrieffer superconducting MoRe films. The resonator consists of 30-nm-thick YBCO films deposited on both sides of a 0.45-mm-thick crystalline sapphire substrate, maintaining substrate-defined mirror parallelism without the need for alignment systems. Using time-domain spectroscopy and high-resolution backward-wave oscillator spectroscopy, we investigate the transmission spectra of the resonator across the frequency range 5--55 cm\textsuperscript{-1} (0.15--1.65 THz) and temperatures from 5 to 300 K, with resolved resonances from 7 to 33 cm$^{-1}$. Below $T_c=89$ K, the transmission resonances narrow markedly. At 5 K, selected resonances exhibit linewidths down to 0.043 cm$^{-1}$, quality factors $Q=150$--$300$, and peak power transmittances of 0.47--7.3\%. Quality factors of order 100 persist near 50 K. The large negative dielectric permittivity associated with superconducting screening supports strong mirror reflectivity, whereas finite dissipative conductivity, consistent with nodal quasiparticle absorption, limits the peak transmittance. Comparison with a previously investigated \MoRe{}-based resonator reveals a frequency-dependent trade-off: MoRe provides greater peak transmittance at low frequencies, whereas at 28.9 cm$^{-1}$ (0.87 THz), the YBCO device exhibits both a higher quality factor (260 vs 30) and greater peak transmittance (7.3\% vs 1.6\%). These results demonstrate the potential of high-temperature superconducting films for monolithic THz resonators operating over an extended frequency range and at temperatures substantially above those accessible to superconducting MoRe mirrors, providing a basis for selecting superconducting mirrors for THz applications.
\end{abstract}
\maketitle
\section{Introduction}

The terahertz (THz) frequency range (0.1--10 THz) has attracted rapidly growing interest due to its unique potential for high-speed wireless communications, spectroscopy, sensing, biomedical imaging, and security applications \cite{pacheco,consolino,yu}. Among the key building blocks of many THz systems is the Fabry--Pérot (FP) resonator, which enables frequency-selective filtering, enhancement of light--matter interaction, and precise determination of material properties \cite{braakman,tofani,hindle,papari}. The performance of such resonators is primarily governed by mirror reflectivity and internal losses, which directly determine the achievable finesse, peak transmittance, and quality factor of the device. Despite significant progress, the realization of compact high-Q FP resonators in the THz range remains challenging. Conventional metallic mirrors (grids, meshes) introduce ohmic losses that can limit resonator performance \cite{tofani,hindle}. Recent efforts have therefore focused on improving mirror designs using photonic and metamaterial approaches, including metasurface-based reflectors and subwavelength Bragg structures \cite{tian,alameta}. While these approaches allow engineering of phase and amplitude response, metal-based implementations do not eliminate dissipative losses inherent to metals.

Superconducting (SC) materials provide a fundamentally different route toward effective THz FP resonators. For fully gapped BCS-type superconductors, below the SC gap frequency ($f<2\Delta/h$; $\Delta$ is the SC energy gap and $h$ is Planck's constant) and at low enough temperatures below the critical temperature T\textsubscript{c}, they exhibit extremely low losses, and high reflectivity due to large negative dielectric permittivity caused by inductive response of the SC condensate \cite{tinkham,zhukova}. Recent studies \cite{zhukova,terentiev}, using the low-temperature s-wave superconductor MoRe as an example, demonstrated the feasibility of fabricating a compact monolithic THz FP resonator by depositing a superconducting film on each side of a plane-parallel plate of a high-resistance semiconductor. This geometry automatically maintains substrate-defined parallelism of the mirrors and thus eliminates the need for additional alignment systems. The idea of using a single plane-parallel dielectric plate coated on both sides with high-temperature superconducting (HTSC) films as a Fabry--Pérot etalon was suggested by Pechen et al. \cite{pechen1994}. The authors demonstrated single-plate far-infrared FP etalons based on \YBCO{} films deposited on both sides of Si plates. They reported resonances at low temperatures with finesse 10--20, peak transmissivities 0.05--0.4, and quality factors up to $Q\approx180$ near 2 THz. However, the typical 3-GHz resolution of the used Fourier-transform spectrometer limited the quantitative characterization of narrow resonances. That work did not provide a systematic set of resonance parameters as functions of both temperature and frequency in the SC state, and did not compare the performance of the HTSC etalon with that of low-$T_c$ superconducting resonators. As a result, the broad-band capabilities, operating limits, and practical advantages of monolithic HTSC-based FP resonators relative to their low-$T_c$ counterparts were not established by that study. The present work addresses this gap.

Use of HTSC films as reflectors of FP resonators presents specific challenges. On the one hand, HTSCs offer clear practical advantage enabling operation of the resonators at significantly higher temperatures, which is crucial for practical applications. In addition, their larger characteristic SC energy scale potentially extends the operational frequency range toward the far-infrared \cite{basov}. On the other hand, the d-wave symmetry of the order parameter in these compounds leads to nodal quasiparticle excitations and therefore to residual sub-gap absorption, which may reduce the achievable peak transmission and degrade the quality factor of the resonator even at temperatures well below the SC transition temperature. Moreover, the fabrication of high-quality epitaxial HTSC films on both sides of a single dielectric substrate remains a significant experimental challenge due to constraints in growth compatibility. Early experimental studies of FP resonators based on \YBCO{} films employed configurations with two separate dielectric substrates with films arranged face-to-face with a metal ring spacer \cite{renk,pechen1992}. The authors reported resonances (with finesse 10--30 and peak transmittance Tr\textsubscript{peak} = 20--60\%) which were actually caused by interference of the radiation within the substrates, while the resonances associated with direct reflections between the SC films had a much smaller peak transmissivities, as is illustrated in Fig.~\ref{fig:8} in Appendix~\ref{app:two}.

\begin{figure*}[!tbp]
\centering
\includegraphics[width=0.95\textwidth]{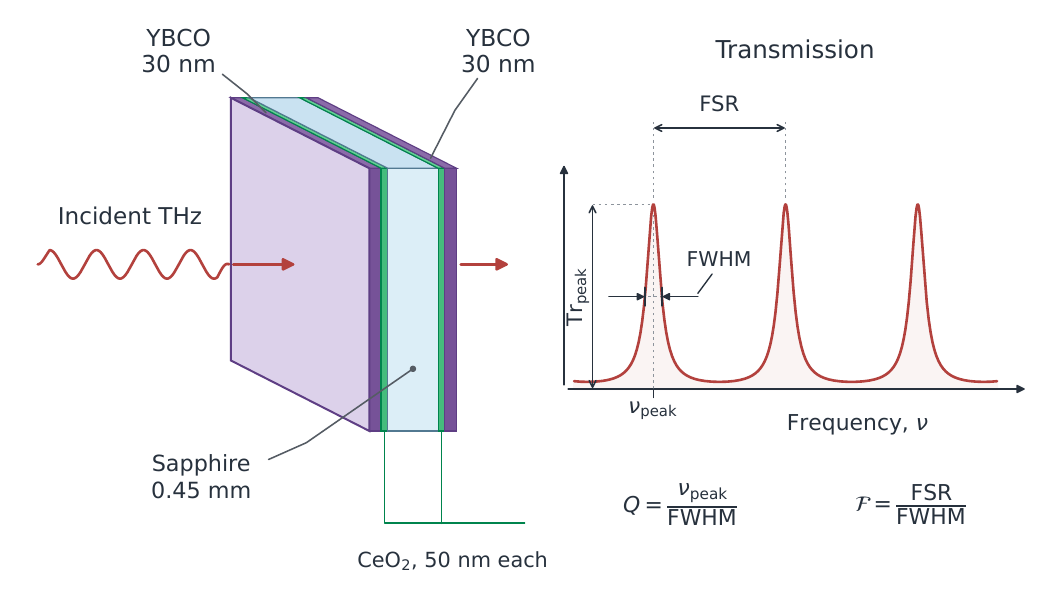}
\caption{Schematic of the monolithic Fabry--P\'erot resonator: 30-nm-thick \YBCO{} films are deposited on both faces of a 0.45-mm-thick sapphire substrate, with a 50-nm-thick CeO$_2$ buffer layer at each film--substrate interface. The schematic transmission spectrum defines the resonance frequency $\nu_{\rm peak}$, peak power transmittance ${\rm Tr}_{\rm peak}$, full width at half maximum (FWHM), free spectral range (FSR), quality factor $Q=\nu_{\rm peak}/{\rm FWHM}$, and finesse $\mathcal F={\rm FSR}/{\rm FWHM}$ used to characterize the resonances in Table~\ref{tab:res}.}
\label{fig:1}
\end{figure*}

In this work, we implement a monolithic THz Fabry--Pérot resonator based on \YBCO{} films deposited on both sides of a plane-parallel dielectric (crystalline sapphire) substrate (Fig.~\ref{fig:1}). We systematically investigate the frequency (\ensuremath{\nu}=5 -- 55 cm\textsuperscript{-1} or 0.15 -- 1.65 THz) and temperature (T=5--300 K) dependences of the resonator transmission spectra, extract the resonance linewidth, quality factor, finesse, and peak power transmittance, and benchmark them against previously reported low-temperature SC MoRe systems. The resolved resonances extend from approximately 7 to 33 cm$^{-1}$, down to 5 K. The principal result is the quantitative comparison of BCS and HTSC resonators. Additional results include the opposite cooling trends of low- and high-frequency YBCO peak transmittance and the frequency-dependent balance between linewidth and transmitted power relative to MoRe. These results characterize the capabilities and limitations of the present YBCO device beyond the measurements of Ref.~\cite{pechen1994}, establishing its potential for practical THz photonic devices operating at elevated temperatures and frequencies relative to the compared MoRe device.

\section{Experimental details}

\subsection{Preparation of the YBCO Fabry--Pérot resonator}

The Fabry--Perot resonator was fabricated on a plane-parallel, single-crystal sapphire substrate (r-cut), 10 \ensuremath{\times} 10 mm\textsuperscript{2} in area and 0.45 mm thick. \YBCO{} films, 30 nm thick, were deposited on both sides of the substrate. A 50-nm-thick CeO$_2$ buffer layer was first deposited to prevent chemical interaction between the superconducting film and the substrate and to improve their structural compatibility, enabling the growth of high-quality epitaxial \YBCO{} films \cite{boryakov}.

The CeO$_2$ buffer layer was deposited by pulsed-laser deposition (PLD) from a ceramic CeO$_2$ target using a KrF excimer laser (wavelength 248 nm; pulse duration 27 ns; repetition rate 50 Hz; pulse energy 350 mJ; laser spot size on the target 1 \ensuremath{\times} 4 mm\textsuperscript{2}). Deposition was carried out in an oxygen atmosphere at a pressure of 27 Pa and a substrate temperature of 840 \ensuremath{^\circ}C. The CeO$_2$ deposition rate under these conditions was 0.04 nm/pulse.

The \YBCO{} films were deposited by dc magnetron sputtering using the technique described in Ref. \cite{vendik}, with modifications to optimize the deposition on CeO$_2$-buffered sapphire. A stoichiometric ceramic target was sputtered in an Ar (50\%)/O$_2$ gas mixture at a pressure of 65 Pa and a substrate temperature of 840 \ensuremath{^\circ}C. The resulting \YBCO{} deposition rate was approximately 1 nm/min.

Radiative heating was used during the deposition of both the buffer and superconducting layers, eliminating direct contact between the substrate and the heater and thereby enabling high-quality films to be deposited on both sides of the substrate. During deposition of the second \YBCO{} film, the opposite side of the sample was covered with a sapphire plate to prevent redeposition of the sputtered material. This procedure differs from that used in Ref. \cite{vendik}, where the opposite side was not protected in this way.

The possible modification of the first \YBCO{} film during deposition of the second film is largely reversed during subsequent cooling in an oxygen atmosphere. In particular, an oxidation stage at approximately 550 \ensuremath{^\circ}C can restore oxygen-depleted \YBCO{} films after vacuum annealing; recovery is not universal for all types of degradation \cite{drozdov,mogro}. The validity of this approach is further supported by previous studies of double-sided \YBCO{} films on sapphire, in which no significant difference between the characteristics of the films on the two sides was observed \cite{lorenz}.

The film thickness and the temperature dependence of the dc conductivity were characterized using a control sample grown under identical conditions on a sapphire substrate of the same type as that used for the Fabry--Perot resonator. Silver contacts were fabricated on the control sample for electrical measurements. The film thickness was determined by X-ray diffraction. The temperature dependence of the film resistance was measured using a four-probe configuration, and the conductivity was calculated using the van der Pauw method. The dc and the THz conductivities in the normal state coincided within experimental uncertainties.

\subsection{Terahertz measurements}

The complex (amplitude and phase) transmission coefficient spectra of the fabricated resonator were measured in a quasi-optical configuration using a commercial Menlo Systems Tera K15 time-domain spectrometer (TDS) (frequency resolution $\gtrsim0.3$ cm$^{-1}$) and the coherent source backward-wave oscillator (BWO) spectrometer (frequency resolution $\delta\nu/\nu=10^{-5}$--$10^{-6}$ \cite{gorshunov}). The performance of the resonators was characterized by analyzing the peaks observed in the spectra of the power transmittance Tr(\ensuremath{\nu}) which appeared due to interference of the THz radiation after its multiple reflections at the SC films on the substrate interfaces. The BWO-spectrometer was used to record the resonator performance in the SC state when the interferometric resonances were too narrow to be resolved by the TDS spectrometer. A home-built helium-flow cryostat equipped with Mylar windows was used for cryogenic measurements. To analyze the resonator performance, we determined the temperature-dependent THz spectra of the real parts of the permittivity \ensuremath{\epsilon^{\prime}}(\ensuremath{\nu},T) and the ac conductivity \ensuremath{\sigma}(\ensuremath{\nu},T) of the YBCO films. The developed software solves two nonlinear equations for the modulus and phase of the complex field transmission coefficient $t(\epsilon',\sigma)=|t|\exp(i\varphi)$ of a three-layer ``film-substrate-film'' system, with ${\rm Tr}=|t|^2$ for air on both sides. The full multilayer Fresnel expressions were used \cite{born}. In the SC state, the properties of the films were additionally determined by fitting separate resonances measured by the BWO spectrometer, as described in detail in \cite{gorshunov,zhukova}. The temperature-dependent spectra of the complex permittivity of the sapphire substrate were determined from separate measurements performed on a bare substrate placed in the cryostat along with the resonator.

\section{Results and discussion}

\subsection{THz properties of \YBCO{} films}

\begin{figure}[!tbp]
\centering
\includegraphics[width=\columnwidth]{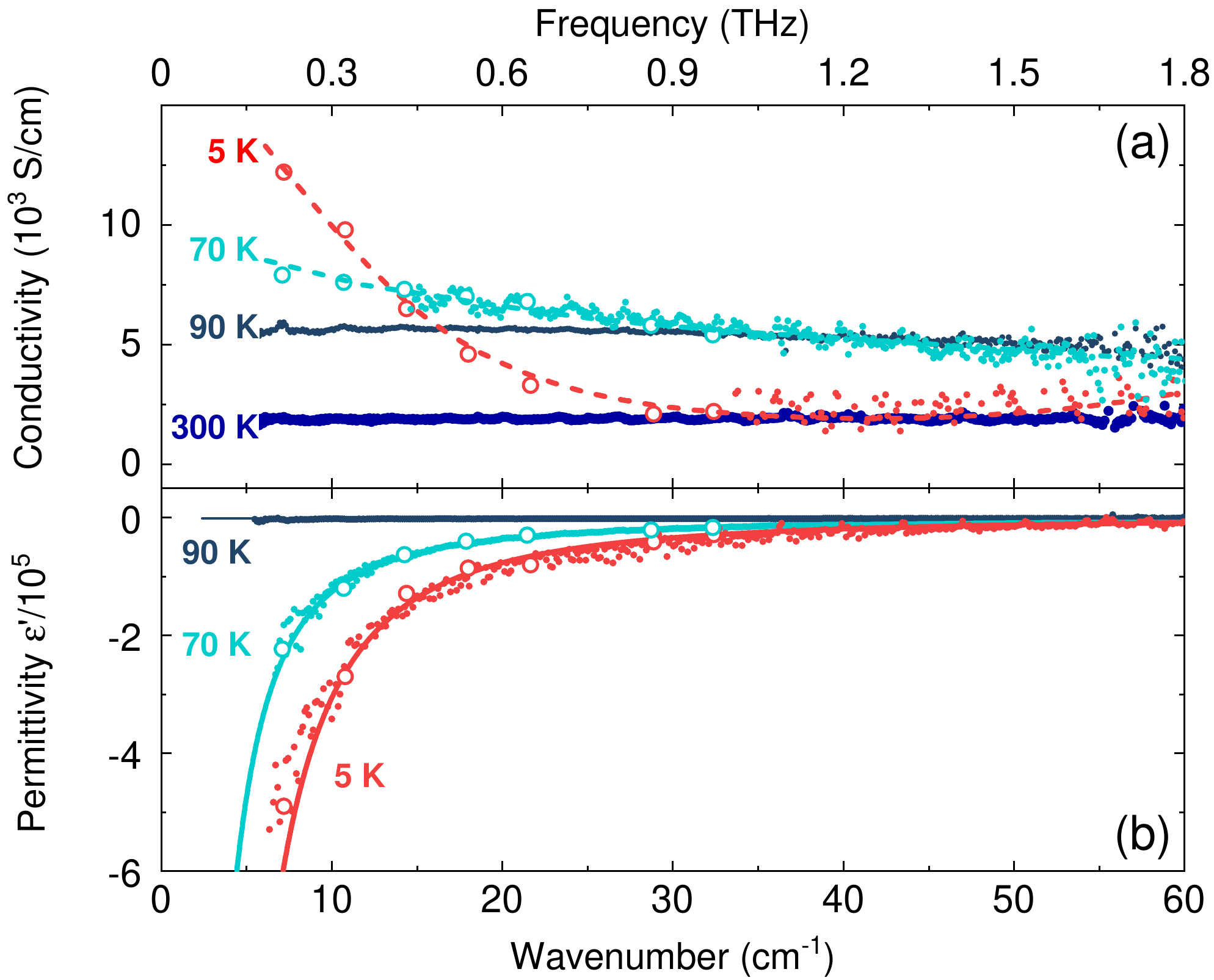}
\caption{Temperature dependent THz spectra of the (a) AC conductivity and (b) dielectric permittivity of the \YBCO{} films. The full dots show the spectra determined from the complex transmission coefficient spectra measured with the TDS spectrometer. The open dots show the data determined by analyzing interferometric maxima in the transmission coefficient spectra measured using the BWO spectrometer, as described in \cite{gorshunov,zhukova}. The dashed lines in panel (a) are guides to the eye. The solid lines in panel (b) are the results of least-square fit of the permittivity spectra with Eq.~\ref{eq:eps}.}
\label{fig:2}
\end{figure}

\begin{figure}[!tbp]
\centering
\includegraphics[width=\columnwidth]{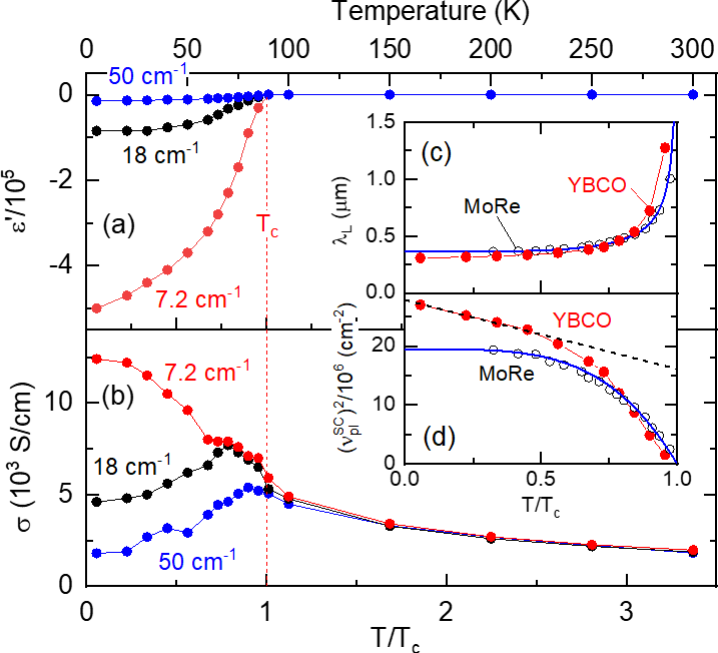}
\caption{Temperature evolution of the terahertz electrodynamic response and superconducting condensate parameters of 30 nm \YBCO{} films. (a) Real part of the dielectric permittivity \ensuremath{\epsilon^{\prime}}(T) measured at 7.2, 18 and 50 cm\textsuperscript{-1}. The sharp decrease of \ensuremath{\epsilon^{\prime}} below T\textsubscript{c} reflects the inductive response of the superconducting condensate (see Eq.~\ref{eq:eps}). (b) AC conductivity \ensuremath{\sigma}(T) at the same frequencies. The finite conductivity below T\textsubscript{c} indicates residual sub-gap quasiparticle absorption characteristic of nodal high-T\textsubscript{c} superconductors \cite{basov}. Inset (c) shows London penetration depth \ensuremath{\lambda}\textsubscript{L}(T) calculated as \ensuremath{\lambda}\textsubscript{L}=(2\ensuremath{\pi}\ensuremath{\nu}\textsubscript{pl}\textsuperscript{SC})\textsuperscript{-1}. For 30 nm thick \MoRe{} film (data from \cite{zhukova,terentiev}), the solid line represents \ensuremath{\lambda}\textsubscript{L}(T)=\ensuremath{\lambda}\textsubscript{L}(0){[}1-(T/T\textsubscript{c})\textsuperscript{4}{]}\textsuperscript{-1}\textsuperscript{/}\textsuperscript{2} with the zero-temperature value \ensuremath{\lambda}\textsubscript{L}(0)\ensuremath{\approx}0.36 \ensuremath{\mu}m. For \YBCO{}, the value of \ensuremath{\lambda}\textsubscript{L}(0)\ensuremath{\approx}0.30 \ensuremath{\mu}m can be extracted by extrapolating the dependence to T=0 K. Inset (d) shows squared superconducting condensate plasma frequency {[}\ensuremath{\nu}\textsubscript{pl}\textsuperscript{SC}(T){]}\textsuperscript{2} (spectral weight), extracted from the permittivity data versus T/T\textsubscript{c}. The data for 30 nm thick \MoRe{} film from \cite{zhukova,terentiev} are shown for comparison and fitted by the Gorter-Casimir two-fluid relation {[}\ensuremath{\nu}\textsubscript{pl}\textsuperscript{SC}(T){]}\textsuperscript{2}={[}\ensuremath{\nu}\textsubscript{pl}\textsuperscript{SC}(0){]}\textsuperscript{2}{[}1-(T/T\textsubscript{c})\textsuperscript{4}{]} (blue line), while the low-temperature \YBCO{} data are approximated by a linear dependence consistent with d-wave symmetry of the SC gap. The contrasting low-temperature behavior is consistent with a nodeless BCS-like response in \MoRe{} and a nodal superconducting gap in \YBCO{}.}
\label{fig:3}
\end{figure}

The obtained THz electrodynamic properties of the studied \YBCO{} films are in general agreement with data reported previously for YBCO. In the normal state, the \ensuremath{\sigma}(\ensuremath{\nu}) and \ensuremath{\epsilon^{\prime}}(\ensuremath{\nu}) spectra are nearly dispersionless, indicating a metal-type response in the low-frequency limit (\ensuremath{\nu} \textless\textless{} \ensuremath{\gamma}, where \ensuremath{\gamma} is the scattering rate of charge carriers) of the Drude conductivity model \cite{sokolov}, Fig.~\ref{fig:2}(a,b). Upon cooling toward T\textsubscript{c}, the normal-state permittivity remains close to zero, \ensuremath{\epsilon^{\prime}}(\ensuremath{\nu}) \ensuremath{\approx} 0 while the conductivity increases substantially, see Fig.~\ref{fig:2}(a,b). Pronounced changes in both \ensuremath{\sigma}(\ensuremath{\nu}) and \ensuremath{\epsilon^{\prime}}(\ensuremath{\nu}) spectra are observed upon the transition into the SC state, as shown in Fig.~\ref{fig:2}(a,b) and Fig.~\ref{fig:3}. The suppression of the conductivity observed above 20-30 cm\textsuperscript{-1} to values significantly above zero even at the lowest temperature investigated, T = 5 K \textless\textless{} T\textsubscript{c}, together with the pronounced frequency dependence of \ensuremath{\sigma}(\ensuremath{\nu}) is consistent with previous measurements of the terahertz response of \YBCO{}. This behavior reflects the superconducting redistribution of spectral weight, while the finite sub-gap conductivity is associated with the nodal structure of the d-wave order parameter and the resulting quasiparticle excitations (see, e.g., \cite{basov}), with a possible additional contribution from imperfections in the films. In parallel, the real part of the permittivity becomes strongly negative below T\textsubscript{c} (e.g., \ensuremath{\epsilon^{\prime}} \ensuremath{\approx} -5 \ensuremath{\times} 10\textsuperscript{5} at \ensuremath{\nu} \ensuremath{\approx} 7 cm\textsuperscript{-1} and T = 5 K, see Fig.~\ref{fig:2}(b)). The observed frequency dependence can be described by

\begin{equation}\epsilon'(\nu)=-\left(\frac{\nu_{\rm pl}^{\rm SC}}{\nu}\right)^2.\label{eq:eps}\end{equation}

This expression represents the inductive response of the SC condensate associated with the zero-frequency delta function in the conductivity spectrum \cite{tinkham}. Here, \ensuremath{\nu}\textsuperscript{SC}\textsubscript{pl} is the plasma frequency of the SC condensate. Least-square fitting of the \ensuremath{\epsilon^{\prime}}(\ensuremath{\nu}) spectra in the SC state with Eq.~\ref{eq:eps} (lines in Fig.~\ref{fig:2}(b)) allows the SC condensate plasma frequency \ensuremath{\nu}\textsuperscript{SC}\textsubscript{pl} to be determined and, consequently, the London penetration depth to be calculated as \ensuremath{\lambda}\textsubscript{L} = (2\ensuremath{\pi}\ensuremath{\nu}\textsuperscript{SC}\textsubscript{pl})\textsuperscript{-1}. The squared SC condensate plasma frequency {[}\ensuremath{\nu}\textsuperscript{SC}\textsubscript{pl}($T/T_c$){]}\textsuperscript{2} (proportional to the condensate spectral weight and SC carrier density) and the \ensuremath{\lambda}\textsubscript{L}($T/T_c$) are shown in Fig.~\ref{fig:3}(d,c) along with the corresponding data for s-wave SC MoRe film from \cite{zhukova,terentiev}.

The temperature dependence of the \YBCO{} data in the SC state differs qualitatively from that of the nodeless \MoRe{} film. In YBCO, {[}\ensuremath{\nu}\textsuperscript{SC}\textsubscript{pl}(T){]}\textsuperscript{2} decreases approximately linearly with temperature at low T/T\textsubscript{c}, the behavior that is consistent with the d-wave symmetry of the SC order parameter in YBCO. Nodal quasiparticles can contribute to the finite residual sub-gap conductivity observed below T\textsubscript{c} \cite{basov}. Extrapolation of \ensuremath{\lambda}\textsubscript{L}(T) to zero temperature gives \ensuremath{\lambda}\textsubscript{L}(0) \ensuremath{\approx} 0.30 \ensuremath{\mu}m for the present 30-nm-thick \YBCO{} films. This value is larger than the penetration depth typically reported for high-quality optimally doped YBCO single crystals, for which \ensuremath{\lambda}\textsubscript{ab}(0) is generally of the order of 0.14--0.18 \ensuremath{\mu}m \cite{hardy}. Such a difference is not unexpected for thin films whose penetration depth is known to depend strongly on film quality, oxygen stoichiometry, disorder and defects. A relevant comparison is provided by THz measurements of YBa$_2$Cu$_3$O$_7$ thin films by de Vaulchier et al. \cite{vaulchier}. Using transmission measurements at 120, 330 and 510 GHz, these authors obtained \ensuremath{\lambda}(0) \ensuremath{\approx} 1750 Å (0.175 \ensuremath{\mu}m) for a high-quality film, while a lower-quality film exhibited \ensuremath{\lambda}(0) \ensuremath{\approx} 3600 Å (0.36 \ensuremath{\mu}m). The latter value is close to that obtained in the present work. Thus, our value \ensuremath{\lambda}\textsubscript{L}(0) \ensuremath{\approx} 0.30 \ensuremath{\mu}m should not be regarded as anomalously large for a YBCO thin film; rather, it falls within the experimentally observed range of penetration depths reported for thin-film samples.

\subsection{Characterization of HTSC YBCO resonator and comparison with BCS resonator}

\begin{figure}[!tbp]
\centering
\includegraphics[width=\columnwidth]{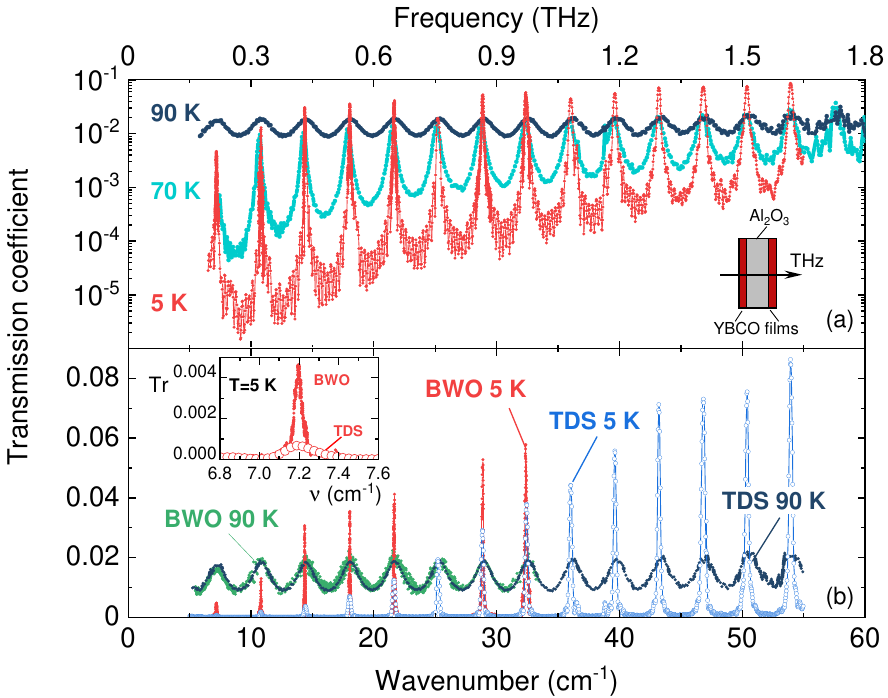}
\caption{Terahertz spectra of the transmission coefficient of a Fabry--Pérot resonator consisting of a 0.45 mm thick sapphire plane-parallel substrate and 30 nm thick \YBCO{} films deposited on its planes. The spectra were measured at temperatures above (T = 90 K) and below (T = 70 K, 5 K) the superconducting transition temperature T\textsubscript{c} =89 K of the films. The interferometric pattern is fully reproduced by the TDS (open dots) and the coherent source BWO (full dots) spectrometers in the normal state at T = 90 K, but the frequency resolution of the TDS spectrometer (\ensuremath{\Delta}\ensuremath{\nu} \ensuremath{\approx} 0.3 cm\textsuperscript{-1}) is too low to record the peaks at all frequencies in the SC state at T=5 K. Here, up to a frequency of \ensuremath{\approx}33 cm\textsuperscript{-1}, the spectra were measured using BWO spectrometer, which has a resolution of \ensuremath{\Delta}\ensuremath{\nu}/\ensuremath{\nu} \ensuremath{\approx} 10\textsuperscript{-5}--10\textsuperscript{-6}. The inset in panel (b) shows the lowest-frequency resonance recorded by the TDS and BWO spectrometers. The FWHM for the resonance is \ensuremath{\approx}0.045 cm\textsuperscript{-1} (1.35 GHz), as recorded by the BWO spectrometer.}
\label{fig:4}
\end{figure}

We now consider the THz performance of the Fabry--Pérot resonator consisting of a sapphire plane-parallel substrate and the \YBCO{} films with the THz properties described above and compare it with the performance of the MoRe resonator described in \cite{zhukova,terentiev}. Figure~\ref{fig:4}(a,b) displays the measured transmission coefficient spectra of the resonator at selected temperatures above and below~\(T_{c}\). In the normal state (e.g.,~\(T = 90\)~K and above), the spectra exhibit a regular interference pattern with relatively broad peaks, characteristic of relatively weakly reflecting metal-like YBCO films covering the sapphire substrate. The pattern is fully reproduced by both the TDS and BWO spectrometers. Upon cooling to the SC state (e.g.,~\(T = 70\)~K and 5 K), the transmission peaks become much narrower owing to the enhanced reflectivity of the YBCO mirrors. At T=5 K, the resonances are so sharp that they cannot be resolved by the TDS spectrometer; therefore, the high-resolution BWO spectrometer was employed. The inset in Fig.~\ref{fig:4}(b) compares the lowest-frequency resonance measured by both spectrometers, clearly showing that the BWO resolves a full width at half maximum (FWHM) of about 0.045 cm\textsuperscript{-1}, whereas the TDS data appear as a broadened envelope. Pechen et al. \cite{pechen1994} likewise reported instrumental broadening: improving their Fourier-transform resolution from the typical 3 GHz to 1.6 GHz increased the measured peak transmission and narrowed the resonances. In our case, the BWO resolution is well below the approximately 1.3 GHz linewidth of the lowest-frequency resonance.

The key parameters of the resonances at 5 K are summarized in Table~\ref{tab:res}. For comparison, the corresponding values for the MoRe resonator (from Ref. \cite{terentiev}) are given in parentheses. At 7.2 cm\textsuperscript{-1}, the YBCO resonator shows a peak transmittance of only 0.47\,\% (MoRe: approximately 5\% at its nearby mode near 6 cm$^{-1}$), but the quality factors and FWHMs are comparable (167 vs. 180 and 0.043 vs. 0.034 cm$^{-1}$). At 18.05 cm\textsuperscript{-1}, the YBCO resonator achieves a~\(Q\)~of 300 (MoRe: 150) while the transmittance is 3.6\,\% (MoRe: 20\,\%). At higher frequencies (28.9 and 32.4 cm\textsuperscript{-1}), the MoRe resonator degrades severely (\(Q \approx 29\)~and 32, respectively), whereas the YBCO resonator retains high~\(Q\)~values of 263 and 154, respectively. This cross-over behaviour is consistent with the different gap scales and absorption mechanisms in the YBCO and MoRe materials, as discussed below.

\begin{table}[!tbp]\setlength{\tabcolsep}{2pt}\footnotesize
\caption{Parameters of the resonances observed at 5 K for Fabry-Perot resonator formed by superconducting YBCO films deposited on both sides of sapphire substrate 0.45 mm thick: \ensuremath{\nu}\textsubscript{peak} -- peak frequency, Tr\textsubscript{peak} -- peak transmissivity, FWHM - full width at half maximum, Q -- quality factor, and $\mathcal F$ -- finesse. Data in parentheses correspond to the 5 K data obtained at approximately the same frequencies for a Fabry-Perot resonator consisting of a high-resistivity plane-parallel silicon substrate (0.5 mm thick) and films of low-temperature superconductor \MoRe{} (30 nm thick) deposited on its planes \cite{terentiev}.}\label{tab:res}
\begin{ruledtabular}
\begin{tabular}{ccccc}
$\nu_{\rm peak}$ (cm$^{-1}$) & $\mathrm{Tr}_{\rm peak}$ (\%) & FWHM (cm$^{-1}$) & $Q$ & $\mathcal F$ \\
7.2 & 0.47 (5) & 0.043 (0.034) & 167 (180) & 84 (100) \\
18.05 & 3.6 (20) & 0.06 (0.12) & 300 (150) & 61 (24) \\
28.9 & 7.3 (1.6) & 0.11 ($\sim$1) & 263 (29) & 32 ($\sim$3) \\
32.4 & 5.3 (1.3) & 0.21 ($\sim$1) & 154 (32) & 17 ($\sim$3) \\
\end{tabular}
\end{ruledtabular}
\end{table}

The comparison also distinguishes spectral selectivity from transmitted power. At 18.05 cm$^{-1}$ (0.54 THz), YBCO doubles $Q$ but transmits approximately 5.6 times less power than MoRe. At 28.9 and 32.4 cm$^{-1}$ (0.87 and 0.97 THz), YBCO provides both higher $Q$ and greater transmission: the $Q$ ratios are approximately 9.1 and 4.8, while the power-transmittance ratios are approximately 4.6 and 4.1. At 28.9 cm$^{-1}$, the corresponding finesse values are 32 for YBCO and approximately 3 for MoRe. The preferred resonator therefore depends on frequency and on the required balance between linewidth and throughput.

It is instructive to compare the present results with the YBCO etalons of Pechen et al. \cite{pechen1994}. Those etalons, based on Si plates coated with 22--37 nm YBCO films, exhibited finesse 10--20 and $Q\approx180$ at approximately 2 THz. The present resonator achieves quality factors of the same order or higher at substantially lower frequencies: $Q$ up to 300 at 18 cm$^{-1}$ (0.54 THz), $Q\approx260$ at 29 cm$^{-1}$ (0.87 THz), and $Q\approx160$ at 32 cm$^{-1}$ (0.96 THz), with finesse up to 84 at 7.2 cm$^{-1}$ (0.22 THz).

\begin{figure}[!tbp]
\centering
\includegraphics[width=\columnwidth]{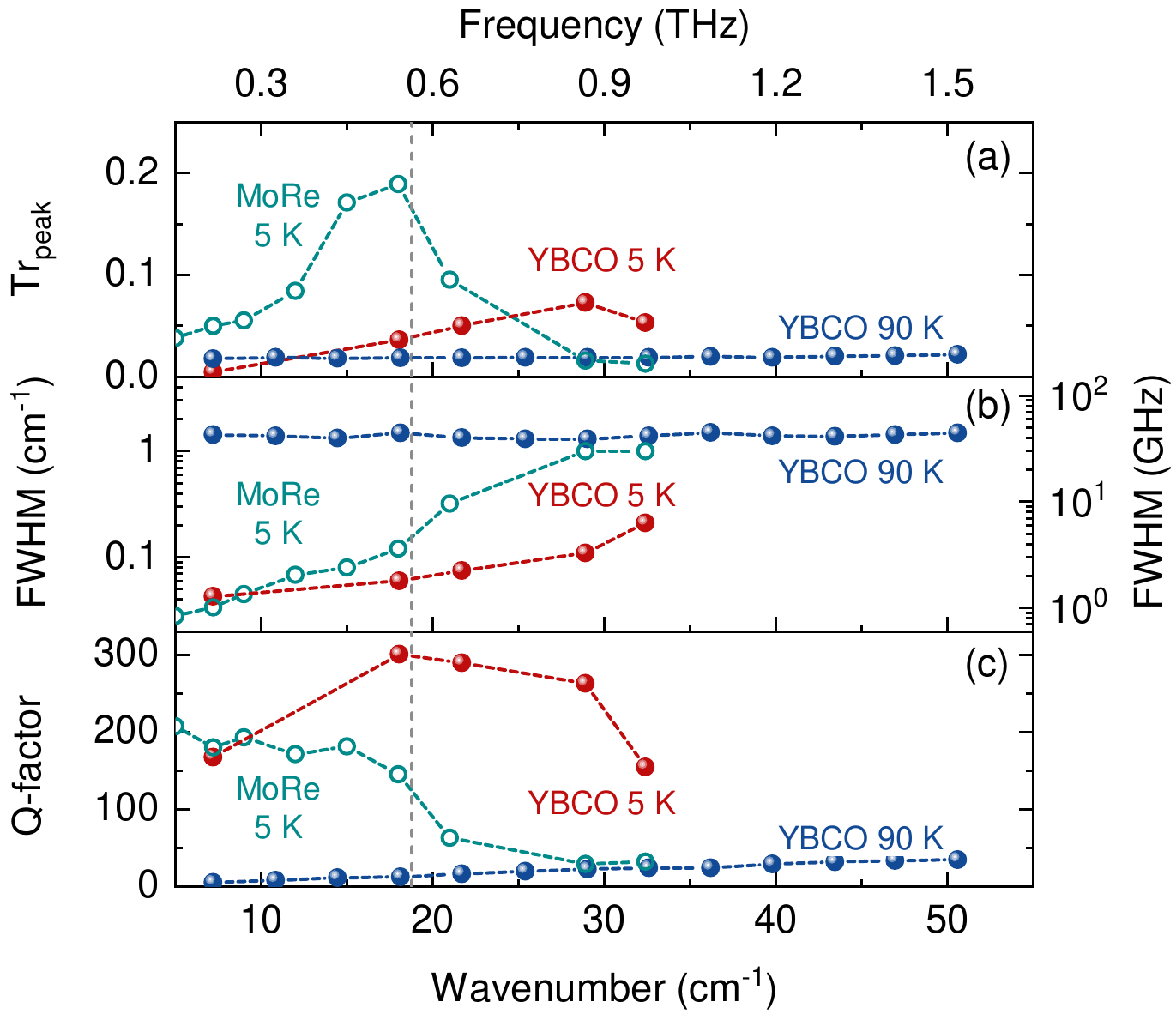}
\caption{Frequency dependences of (a) peak transmittance, (b) FWHM, and (c) quality factor of the Fabry--P\'erot resonances for resonators with 30-nm-thick \YBCO{} films on sapphire (0.45 mm) and 30-nm-thick \MoRe{} films on high-resistivity Si (0.5 mm). The superconducting-state data at 5 K are shown for both resonators; the YBCO data at 90 K are included for comparison. The MoRe data are from Refs.~\cite{zhukova,terentiev}. The vertical dotted line marks the MoRe gap frequency $2\Delta/(hc)$ at 5 K.}
\label{fig:5}
\end{figure}

\begin{figure}[!tbp]
\centering
\includegraphics[width=\columnwidth]{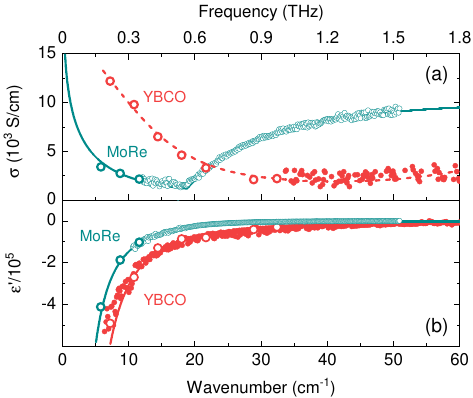}
\caption{Frequency dependences at 5 K of (a) ac conductivity and (b) dielectric permittivity for 30-nm-thick \YBCO{} films on sapphire (0.45\,mm) and for 30-nm \MoRe{} films on high-resistivity Si (0.5\,mm) -- data from Refs. \cite{zhukova,terentiev} shown for comparison. Experimental points are marked by full and open symbols. The dashed line in (a) is a guide to the eye. Solid lines in (a,b) are least-square fits: BCS theory \cite{zimmermann} for MoRe, and Eq.~\ref{eq:eps} for YBCO.}
\label{fig:6}
\end{figure}

Figure~\ref{fig:5}(a--c) illustrates the frequency dependences of peak power transmittance, FWHM, and $Q$ for both YBCO and MoRe devices at 5 K. Just below the MoRe gap frequency, approximately 20 cm$^{-1}$ (Fig.~\ref{fig:6}(a)), the MoRe resonator provides a peak transmittance of about 20\%, $Q\approx150$, and FWHM approximately 0.12 cm$^{-1}$. Toward lower frequencies, its resonances narrow while their peak transmittance decreases. As the frequency decreases, the Q-factor and FWHM of the resonator improve due to the increasingly negative values of permittivity (Fig.~\ref{fig:6}(b)), while Tr\textsubscript{max} decreases due to increasing losses (Fig.~\ref{fig:6}(a)). For the YBCO resonator, the strongly negative permittivity of the films supports their high reflectivity, but finite dissipative conductivity reduces the transmitted peak (Fig.~\ref{fig:6}(a,b)). At 18.05 cm$^{-1}$ YBCO has the higher $Q$, whereas the low-frequency $Q$ values near 6--7 cm$^{-1}$ are comparable.

Above the MoRe gap frequency (\(\nu \gtrsim 20\)~cm\textsuperscript{-1}), the situation changes dramatically. Here, quasiparticle excitations across the gap in MoRe lead to a sharp increase in absorption. Consequently, the MoRe resonator's~\(Q\)~drops precipitously from 150 at 18.05 cm\textsuperscript{-1} to 60 at 21 cm\textsuperscript{-1}, and the FWHM broadens from 0.12 to~\(\sim 0.3\)~cm\textsuperscript{-1}. The peak transmittance also falls from \ensuremath{\approx}0.2 to \ensuremath{\approx}0.1. In contrast, the YBCO resonator maintains a high~\(Q\)~(\ensuremath{\approx}260 at 28.9 cm\textsuperscript{-1} and 160 at 32.4 cm\textsuperscript{-1}) and a relatively stable FWHM (0.1--0.2 cm\textsuperscript{-1}). This is because the maximum YBCO superconducting gap is much larger, so the investigated frequencies remain well below this characteristic scale; nodes in the $d$-wave gap still permit low-frequency absorption. The trade-off is that finite nodal-quasiparticle conductivity and possibly dissipation due to film imperfections contribute to limiting the peak transmittance to a few percent, but YBCO maintains a broad spectral range of high-$Q$ operation.

\begin{figure}[!tbp]
\centering
\includegraphics[width=\columnwidth,height=0.66\textheight,keepaspectratio]{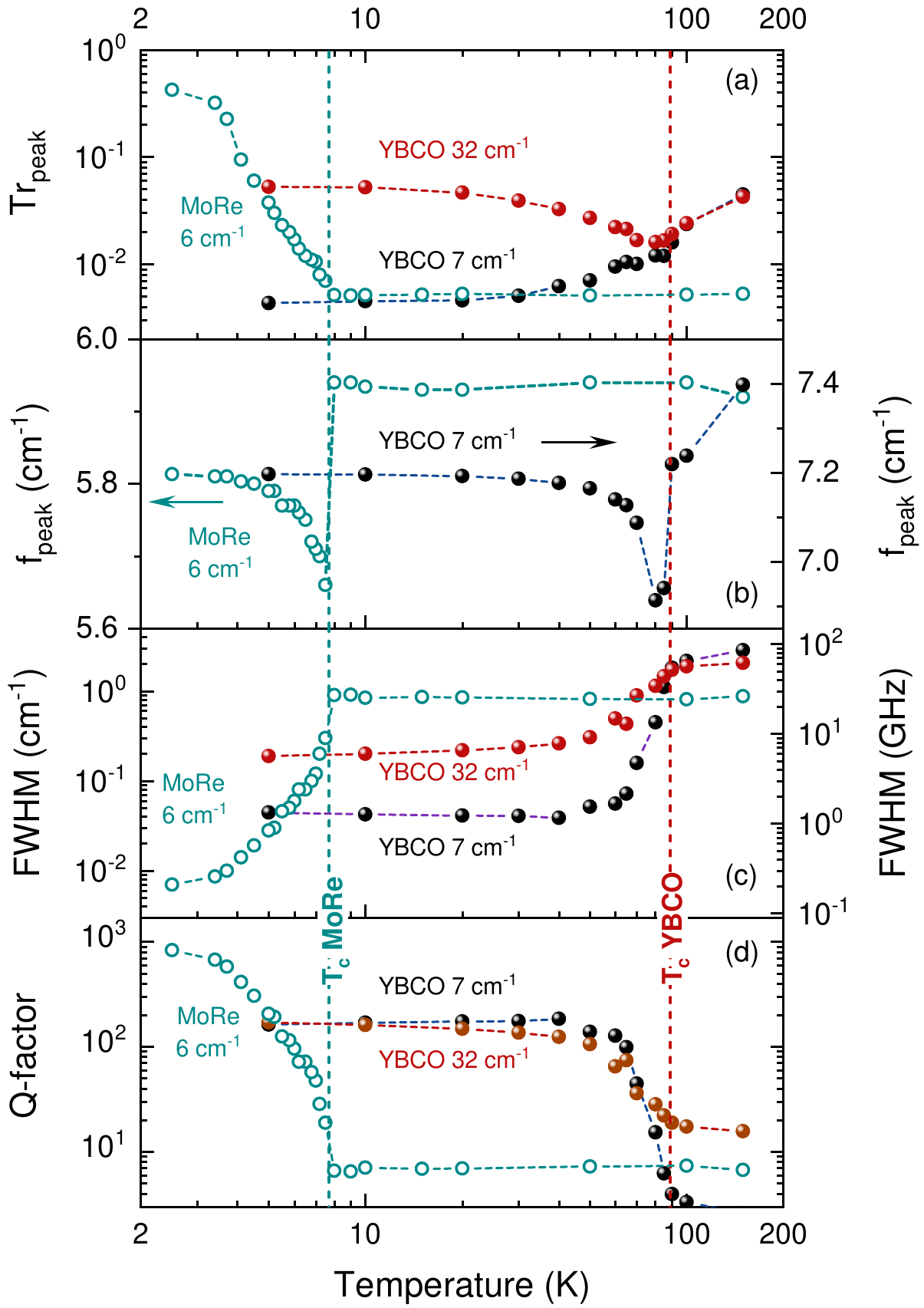}
\caption{Temperature dependences of the (a) peak transmittance, (b) peak frequency, (c) FWHM, and (d) quality factor for interferometric resonances of a Fabry--Pérot resonator with 30-nm YBCO films on a sapphire substrate (0.45\,mm). The resonances are observed at \ensuremath{\approx}7 and \ensuremath{\approx}32\,cm\textsuperscript{-1} (see Fig.~\ref{fig:4}). Corresponding data for a resonator with 30-nm MoRe films on high-resistivity Si substrate (0.5\,mm) are shown for comparison (data from Refs. \cite{zhukova,terentiev}). Vertical lines indicate critical temperatures for both films. Panel (b) shows the low-frequency modes only. In panel (b), the left and right axes refer to the MoRe and YBCO modes, respectively.}
\label{fig:7}
\end{figure}

Figure~\ref{fig:7} presents the temperature dependences of $Q$, FWHM, and peak power transmittance for the YBCO modes near 7 and 32 cm$^{-1}$ and for the MoRe mode near 6 cm$^{-1}$. Several key observations can be made.

First, the quality factor (Fig.~\ref{fig:7}(d)) for YBCO generally increases as the temperature is lowered from~\(T_{c}\)~to 5 K. At 7 cm\textsuperscript{-1}, the~\(Q\)~rises from a low value of Q\ensuremath{\approx}5 at 90 K to about 170 at 5 K, while at 32 cm$^{-1}$ it grows from a value of order 20 near $T_c$ to approximately 154 at 5 K. The improvement is more pronounced near T\textsubscript{c}, where the SC condensate density builds up rapidly (Fig.~\ref{fig:3}(d)), enhancing reflectivity and reducing radiative leakage. For MoRe, the~\(Q\)~of its low-frequency mode (6 cm\textsuperscript{-1}) increases upon cooling below $T_c$, and exceeds the YBCO value on cooling sufficiently below 5 K. The fixed-temperature comparison in Table~\ref{tab:res} is made at 5 K, corresponding to $T/T_c\approx0.7$ for MoRe, while Fig.~\ref{fig:7} also includes lower temperatures. Therefore, the MoRe film is not deeply in the SC state; its properties vary more strongly with temperature in this interval. In contrast, YBCO at 5 K is at~\(T/T_{c} \approx 0.06\), deeply inside the SC state, where the measured parameters vary more weakly with temperature. This weaker temperature dependence is useful for applications requiring stable operation at a given cryogenic temperature.

Second, cooling into the SC state changes the YBCO peak transmittance in opposite directions at low and high frequencies. At comparatively high frequencies, the peak transmittance increases moderately (at 32 cm\textsuperscript{-1}, from about 1.9\% at T=90 K to \ensuremath{\approx}5\% at T=5 K), whereas at lower frequencies it drops abruptly (at 7 cm\textsuperscript{-1}, from \ensuremath{\approx}1.6\% at T=90 K to \ensuremath{\approx}0.4\% at T=5 K). These trends correlate with the dissipative conductivity [Figs.~\ref{fig:2}(a) and \ref{fig:6}(a)], which is suppressed at high frequencies but enhanced at low frequencies on cooling. The peak transmittance is determined by this response together with the changing mirror reflectivity.

Third, the FWHM [Fig.~\ref{fig:7}(c)] decreases on cooling for both YBCO modes, from values of order 1 cm$^{-1}$ near $T_c$ to approximately 0.043 and 0.21 cm$^{-1}$ at 5 K for the low- and high-frequency modes, respectively. The MoRe resonance also narrows on cooling below its own $T_c$. The observed widths include both dissipative loss and leakage through the mirrors.

It is also worth noting the somewhat unexpected nonmonotonic temperature behaviour of the resonance frequencies in resonators with both YBCO and MoRe mirrors near the critical temperature~$T_c$. While the electrodynamic parameters \ensuremath{\sigma} and $\epsilon^{\prime}$ of the films evolve relatively smoothly close to T\textsubscript{c} (Fig.~\ref{fig:3}(a,b)), the frequency position of the peaks exhibits a pronounced non-monotonic variation, as shown in Fig.~\ref{fig:7}(b). The 7 cm$^{-1}$ YBCO peak is nearly stationary at low temperatures, shifts to lower frequency as $T$ approaches $T_c$ from below, and then moves back to higher frequency above the transition. The corresponding peak of the MoRe resonator also shifts downward toward its own $T_c$, before jumping up above the transition. These shifts in the frequency positions of the peaks are determined by the non-monotonic temperature dependence of the phase of the THz radiation reflection coefficient when the radiation is incident on the film from within the substrate, as illustrated in Appendix~\ref{app:phase}.

The comparative analysis of the results obtained highlights the strengths and limitations of the Fabry--Pérot resonator with HTSC YBCO reflectors relative to its counterpart based on conventional BCS-superconducting MoRe films. Relevant parameters include the gap symmetry and the associated dissipative quasiparticle conductivity. In MoRe, the fully gapped SC state provides high transmittance at low frequencies but loses its favorable properties as the frequency approaches the gap frequency and the temperature approaches~\(T_{c}\), both scales significantly lower than the corresponding characteristic scales in YBCO. In YBCO, the nodal gap introduces residual absorption, limiting the peak transmittance, but the large SC energy scale ensures strong reflectivity and high~\(Q\)~over a much broader frequency interval. Thus, MoRe films are advantageous when high resonator performance (high peak transmittance, high $Q$ factor, and narrow FWHM) is required at frequencies well below the gap scale of approximately 20 cm$^{-1}$ at 5 K and at temperatures well below $T_c\approx7$ K, i.e., in the low-frequency part of the THz range and under deep cryogenic conditions. However, its small gap energy and low $T_c$ restrict the usable frequency and temperature intervals. On the other hand, due to its larger characteristic gap scale and critical temperature, YBCO supports high $Q$ factors over a broad frequency range and operation at elevated temperatures. The limitation is residual nodal-quasiparticle absorption and absorption due to film imperfections, which reduce peak transmittance and broaden resonances. Nevertheless, the extrinsic part of this absorption may be reduced by improving film quality, oxygen stoichiometry, and interface sharpness. Moreover, for certain applications, it may be possible to accept lower throughput in favor of a higher $Q$ factor.

Future improvements for YBCO-based resonators should focus on reducing the residual sub-gap conductivity while preserving the large condensate spectral weight by optimizing crystallinity, oxygen stoichiometry, and interface quality---which would increase the peak transmittance without sacrificing the high-Q character.

\section{Conclusion}

We have performed a comprehensive terahertz study of a monolithic Fabry--Pérot resonator employing \YBCO{} films deposited on both faces of a sapphire substrate. While the concept of a single-plate YBCO-based Fabry--Pérot etalon was introduced earlier by Pechen et al. \cite{pechen1994}, the present work substantially extends it by providing broad-band (5--55 cm\textsuperscript{-1}), temperature-dependent (5--300 K) quantitative characterization, high-resolution measurements of narrow superconducting resonances up to approximately 33 cm\textsuperscript{-1}, and a direct comparison with a low-$T_c$ MoRe-based resonator. At 5 K, the resonator exhibits quality factors reaching $Q\approx300$ at 18 cm$^{-1}$ and retains high quality factors ($Q\approx260$ at 29 cm$^{-1}$ and $Q\approx160$ at 32 cm$^{-1}$), notably surpassing the previously reported MoRe-based counterpart in $Q$ in the frequency range above 20 cm$^{-1}$, where the latter suffers from increased quasiparticle absorption due to its much smaller superconducting gap. The large characteristic superconducting energy scale of YBCO supports high-Q operation above the MoRe gap within the measured THz band. However, the peak transmittance is limited to approximately 0.5--7\% by residual sub-gap quasiparticle absorption consistent with the nodal structure of the $d$-wave order parameter. A separate practical advantage is the weak measured temperature dependence of the device parameters at $T/T_c\approx0.06$ (5 K), in contrast to MoRe which operates closer to its critical temperature ($T_c\approx7$ K) under the same 5-K comparison condition and is thus more sensitive to temperature fluctuations. The monolithic design, together with the high-Q performance over a broad spectral range and the possibility of operation at significantly higher temperatures than low-T\textsubscript{c} alternatives, positions YBCO-based resonators as promising candidates for practical THz photonic applications, including frequency-selective filtering and high-resolution spectroscopy. Future improvements in film crystallinity, oxygen stoichiometry, and interface quality may reduce the extrinsic residual losses and further enhance the peak transmittance while preserving the high quality factors demonstrated in this work.

\begin{acknowledgments}

Authors are grateful to the Russian Science Foundation (Grant No. 26-12-00493) for experimental data analysis. ESZ acknowledges funding from the Russian Ministry of Science and Higher Education (Grant No. FSMG-2025-0005) for the THz experiments. AEP, DVM, and SAP thank the Russian Ministry of Science and Higher Education (Grant No. FFUF-2024-0023) for support with sample design and preparation.

\end{acknowledgments}

\appendix
\section{Analysis of the earlier two-plate Fabry--Perot resonator \texorpdfstring{\cite{pechen1992}}{}}\label{app:two}
\begin{figure}[!ht]
\centering
\includegraphics[width=0.9\columnwidth]{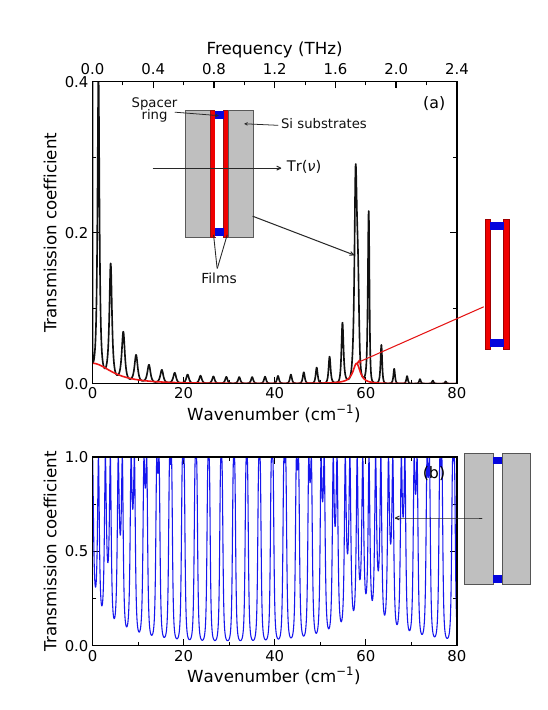}
\caption{Calculated transmission coefficient spectra for layered structures composed of plane-parallel silicon substrates and thin superconducting films, with parameters at T=10 K taken from \cite{pechen1992}. The narrow resonance near 60\,cm\textsuperscript{-1} (black curve, panel (a)) for two films on substrates arranged face-to-face (inset in panel (a)) is strongly affected by interference of THz radiation inside the silicon substrates (see panel (b)), whereas the resonance due to interference of radiation reflected by the films (red curve, sketch to the right of panel (a)) has a significantly smaller amplitude. The intensity of multiple peaks which arise from the interference of radiation within the substrates (panel (b)) is modulated by the transmissivity of the \YBCO{} films (red spectrum in panel (a)). It can be seen that the resonance transmission of the resonator with the free-standing films goes through the minima of the transmission spectrum of the resonator made of the films on the substrates, as is described in \cite{anzin}.}
\label{fig:8}
\end{figure}

In Fig.~\ref{fig:8}, we show the transmission spectra of layered structures consisting of plane-parallel silicon substrates coated with thin superconducting YBCO films, the system studied in Ref.~\cite{pechen1992}. The spectra were calculated using standard Fresnel equations (see, e.g., \cite{born}) with all geometrical and material parameters at T = 10 K taken from \cite{pechen1992}. The calculation shows that the narrow peaks of this coupled structure depend strongly on interference within the silicon substrates; they cannot be identified with the isolated interfilm cavity alone. The latter resonances exhibit substantially lower peak transmittance.

\section{Internal reflection phases and resonance position}\label{app:phase}
\begin{figure}[!tbp]
\centering
\includegraphics[width=\columnwidth]{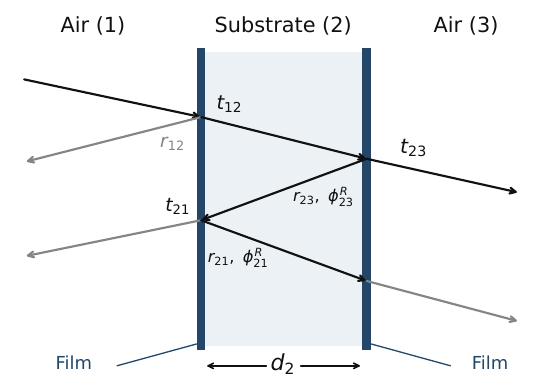}
\caption{Reflection and transmission at the two film-coated faces of the substrate (region 2, thickness $d_2$), with air in regions 1 and 3. The rays are separated schematically; the calculation and experiment use normal incidence. The two internal reflections are $r_{21}$ and $r_{23}$. For identical films and identical exterior media, $r_{21}=r_{23}$ and $\phi_{21}^{R}=\phi_{23}^{R}$.}
\label{fig:9}
\end{figure}

For the geometry in Fig.~\ref{fig:9}, the field transmission coefficient at normal incidence is
\begingroup
\begin{equation}
t=\frac{t_{12}t_{23}e^{ik_0\widetilde n_2d_2}}
{1-r_{21}r_{23}e^{2ik_0\widetilde n_2d_2}},
\qquad k_0=\frac{2\pi}{\lambda_0},\label{eq:amplitude}
\end{equation}
\endgroup
where $\widetilde n_2=n_2+i\kappa_2$ is the substrate index and the coefficients include the film stacks. Both $r_{21}$ and $r_{23}$ describe incidence from the substrate onto a film backed by air. For air on both sides, the power transmittance is
\begingroup
\begin{equation}
\begin{split}
{\rm Tr}=|t|^2&=\frac{|t_{12}t_{23}|^2e^{-2k_0\kappa_2d_2}}
{(1-a)^2+4a\sin^2(\Phi/2)},\\
a&=|r_{21}r_{23}|e^{-2k_0\kappa_2d_2},\\
\Phi&=2k_0n_2d_2+\phi_{21}^{R}+\phi_{23}^{R},
\end{split}\label{eq:airy}
\end{equation}
\endgroup
with $\phi_{ij}^{R}=\arg r_{ij}$. For amplitudes and attenuation that vary slowly across a narrow resonance, the maximum occurs at $\Phi=2\pi m$ ($m$ integer), with ${\rm Tr}_{\max}=|t_{12}t_{23}|^2e^{-2k_0\kappa_2d_2}/(1-a)^2$.

\begin{figure}[!tbp]
\centering
\includegraphics[width=0.95\columnwidth]{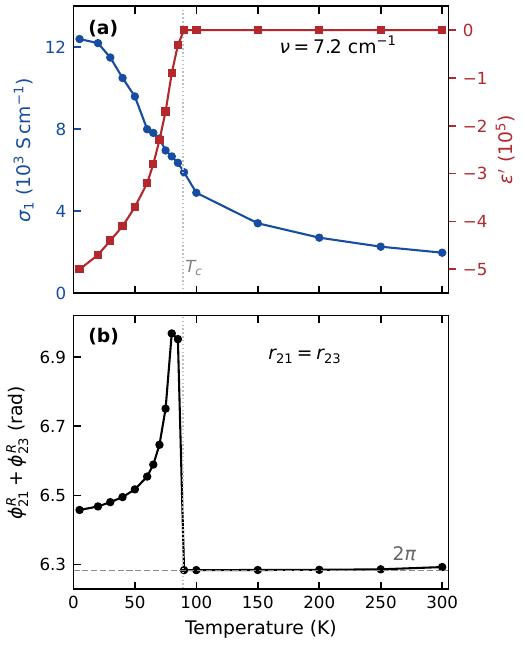}
\caption{(a) Conductivity and real permittivity of the YBCO film at 7.2 cm$^{-1}$, using the tabulated response underlying Fig.~\ref{fig:2}(a,b). (b) Sum of the two internal reflection phases entering Eq.~\ref{eq:airy}, calculated for identical 30-nm films and substrate parameters $n_2=3.1$, $\kappa_2=0$. The dashed horizontal line marks $2\pi$, and the vertical dotted line marks $T_c=89$ K.}
\label{fig:10}
\end{figure}

Figure~\ref{fig:10} shows $\phi_{21}^{R}+\phi_{23}^{R}=2\arg r_{21}$ calculated from the YBCO film response at 7.2 cm$^{-1}$. To isolate the film contribution, the illustrative calculation uses a transparent, temperature-independent substrate index $n_2=3.1$, consistent with the approximate 3.6 cm$^{-1}$ mode spacing for $d_2=0.45$ mm. On the continuous branch near $2\pi$, the sum is 6.458 rad at 5 K, reaches 6.968 rad at the tabulated temperature 80 K, and returns close to $2\pi$ above $T_c$. Thus, the nonmonotonic behavior of the internal reflection phases provides a qualitative explanation for the anomalous temperature dependence of the resonance-peak position observed near $T_c$ in the transmission spectra [Fig.~\ref{fig:7}(b) of the main text].

\end{document}